\documentclass[aps,prl,twocolumn,nofootinbib,floatfix]{revtex4-2}
\usepackage[utf8]{inputenc}
\usepackage[T1]{fontenc}
\usepackage{lmodern}
\usepackage{amsmath,amssymb,graphicx,bm}
\usepackage[colorlinks=true,linkcolor=blue,citecolor=blue,urlcolor=blue]{hyperref}
\newcommand{\ket}[1]{|#1\rangle}
\newcommand{\dd}{\mathrm{d}}

\newcommand{\nug}{\nu_B^{(g)}}
\newcommand{\nue}{\nu_B^{(e)}}
\begin{document}

\title{Weighing an Atom's Rest Energy with Its Own Clock}

\author{G.~Baris~Bagci}
\affiliation{Department of Physics, Mersin University, 33343 Mersin, T\"urkiye}
\author{Adil~Patel}
\affiliation{Department of Physics, Mersin University, 33343 Mersin, T\"urkiye}
\author{Thomas~Oikonomou}
\email[Corresponding author: ]{thomas.oikonomou1@gmail.com}
\affiliation{Institute of Nanoscience and Nanotechnology, National Center for Scientific Research ``Demokritos'', 15341 Agia Paraskevi, Athens, Greece}

\date{December 9, 2026}

\begin{abstract}
Can an atom's own clock determine the frequency $mc^2/h$ that de Broglie associated with its rest mass?
We propose two measurements across one counted interval of a vertical optical lattice. The summed ground-state Bloch spacings give the potential energy difference in frequency units; the clock-transition shift gives the fractional redshift. Their ratio, referred to the lower-site clock, is the trapped atom's ground-state rest energy over $h$ for universal coupling and locally identical traps. Separate ensembles suffice. Published strontium data project about $20\%$ for a first joint measurement.
\end{abstract}
\maketitle

De Broglie associated an internal periodic phenomenon of frequency $\nu_C=mc^2/h$ with a particle at rest and required its phase to track that of the matter wave in every frame \cite{deBroglie}. Einstein's prediction that energy has weight connects this frequency to a measurable comparison \cite{Einstein1911}. Across the same gravitational potential difference $\Delta U$, a stationary atom gains potential energy $m\Delta U$ and a clock changes its rate by the fraction $\Delta U/c^2$. Measuring both quantities would determine $mc^2$ even if the atom never produces a readable tick at $\nu_C$.

We propose to make this comparison with one atomic species in a vertical optical lattice. Label the lower site $n$ and the upper site $n+\Delta n$. Measure the mean ground-state Bloch frequency $\bar\nu_B$ over those sites and the carrier-frequency difference $\delta\nu_{\Delta n}=\nu_{n+\Delta n}-\nu_n$ between the two ends. The measured quantities are
\begin{equation}
 K_{\rm meas}=\frac{\Delta n\,\bar\nu_B}{\delta\nu_{\Delta n}},
 \qquad R_{\rm meas}=\nu_n K_{\rm meas}.
 \label{eq:Kmeas}
\end{equation}
Both spectra are referred to the same time standard. With the time coordinate normalized at the lower site, $R_{\rm meas}=M_gc^2/h$ for identical localized traps and universal coupling to gravity. Here $M_g$ includes the ground-state trapping energy. The site count identifies the common interval. Neither its height in meters nor the local acceleration is an input. The two ensembles can be prepared and interrogated separately at their respective sites, with synchronous carrier comparison.

The gravitational redshift of light \cite{PoundRebka} and the gravitational phase of matter waves \cite{COW} have distinct experimental histories. Interpreting atom gravimetry as a redshift measurement at $\nu_C$ sparked a debate about what clock an atom interferometer reads \cite{MullerNature,WolfCQG,SinhaSamuel,PeilEkstrom,Hohensee,Schleich}. Recoil interferometry subsequently linked a frequency reference to atomic mass \cite{Lan}. A vertical lattice offers a gravitational route. Poli \emph{et al.} compared a Bloch frequency with a classical gravimeter and noted the relevance of the comparison to the redshift interpretation of atom interferometry \cite{Poli}. Chu \emph{et al.} derived the clock shift from the mass defect in the same Wannier--Stark geometry \cite{Chu2025}. Their Eq.~(3) predicts the shift from the known acceleration, lattice period and transition frequency. In Eq.~\eqref{eq:Kmeas}, $g$, the lattice period in meters and the atom's mass are not inputs: the shift and the Bloch spacing are measured across the same sites, and the local carrier frequency is measured with them. Bothwell \emph{et al.} resolved Wannier--Stark transitions to neighboring sites and the redshift gradient within one millimeter-scale sample \cite{Bothwell}, and Warfield \emph{et al.} read clock and gravimetry signals together in a Sr lattice \cite{Warfield}. To our knowledge, neither reports the ratio of independently measured Bloch and carrier differences across the same counted interval. The clock transition thus supplies the potential reference for an independent measurement of the ground-state rest energy.

\begin{figure*}[t]
\centering\includegraphics[width=0.9\textwidth]{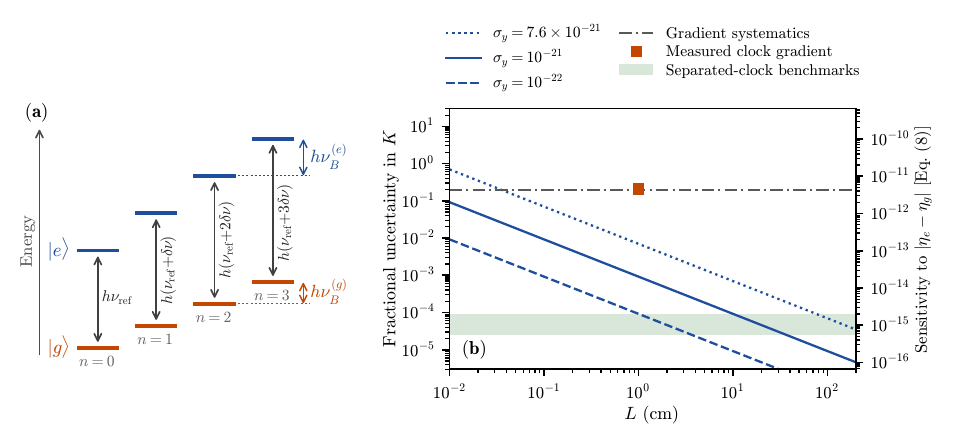}
\caption{\label{fig:one}
(a) Wannier--Stark ladders for the two clock states (schematic).
The carrier shifts by $\delta\nu=\nu_B^{(e)}-\nu_B^{(g)}$
between adjacent sites.
(b) Projected statistical uncertainty in
$K=\nu_B^{(g)}/\delta\nu$ versus the vertical baseline $L$
in a $^{87}\mathrm{Sr}$ lattice. The sloping curves show
$\sigma_y/(gL/c^2)$ for the $\sigma_y$ values in the legend; $7.6\times10^{-21}$ is the differential precision reached within a millimeter-scale sample \cite{Bothwell}, drawn as a projection at every baseline.
The square uses the measured clock gradient and a calculated Bloch frequency to illustrate the projected uncertainty
\cite{Zheng2023}. The dash-dotted line shows the gradient
contribution to the systematic uncertainty for the apparatus of Ref.~\cite{Zheng2023}
(Table~\ref{tab:budget}). The shaded band gives separated-clock
benchmarks \cite{Delva,Takamoto} on the left axis. The right axis
gives the conditional sensitivity to $|\eta_e-\eta_g|$ from
Eq.~\eqref{eq:lever}.}
\end{figure*}

\emph{Rest energy and clock phase.}---For prescribed paths with proper times $\tau_b$, a rest-frame energy eigenstate $a$ acquires the phase $-E_a\tau_b/\hbar$ \cite{Zych2011,ZychBrukner,SchwartzGiulini}. Changing the physical rest energy of every internal state by $\lambda$ multiplies a coherence between paths, $\rho_{ab,a'b'}$, by $e^{-i\lambda(\tau_b-\tau_{b'})/\hbar}$. This operation changes the mass by $\lambda/c^2$. A change of energy origin in the full laboratory Hamiltonian adds a common phase and leaves every observable invariant. On a single path an internal clock reads the phase difference $(E_e-E_g)\tau_b/\hbar$. Two paths with different proper times can carry a relative mass-dependent phase, as in experiments with atoms held at different heights \cite{Xu,PandaNP,Panda}. Its attribution to free propagation or to the holding forces can depend on the description \cite{Schleich,Roura2020}. Equation~\eqref{eq:Kmeas} uses stationary transition frequencies and requires no coherent splitting between the two ensembles.

\emph{Two Wannier--Stark ladders.}---Consider an atom in the internal state $a$ in a vertical
lattice. To leading order in $1/c^2$,
\begin{equation}
H_a=m_ac^2+\frac{p^2}{2m_a}+V_a(z)+m_a g z,\qquad m_a=\frac{E_a}{c^2},
\label{eq:H}
\end{equation}
where $E_a$ is the total rest energy of the state, mass defect included
\cite{ZychBrukner,SchwartzGiulini,Chu2025}, and $V_a(z+d)=V_a(z)$. No magic-wavelength
condition is assumed. With $T_d$ the translation by one period,
\begin{equation}
T_dH_aT_d^\dagger=H_a-m_agd .
\label{eq:cov}
\end{equation}
If $\psi$ is an eigenstate of $H_a$ with energy $E$, then $T_d^{\,n}\psi$ is an eigenstate
with energy $E+n\,m_agd$. Translation thus generates a ladder within each family of resonances, for any periodic $V_a$, with spacing
\begin{equation}
h\nu_B^{(a)}=m_agd=E_a\,x,\qquad x=\frac{gd}{c^2},
\label{eq:ladder}
\end{equation}
the absolute energy of the state times the redshift between adjacent sites. The weight of internal energy likewise shifts the gravitationally bound states of neutrons \cite{Tobar}. (The rungs are
Wannier--Stark resonances with negligible Landau--Zener widths here.) Without the mass
defect this is the ladder on which Wannier--Stark clocks operate \cite{LemondeWolf}. With it
the ladders of the two clock states $g$ and $e$ are unequal [Fig.~\ref{fig:one}(a)], and
the carrier $\ket{g,n}\to\ket{e,n}$ at site $n$ has the frequency $\nu_n=\nu_{\rm ref}+n(\nue-\nug)$,
where the reference-site carrier $\nu_{\rm ref}$ contains all site-independent shifts: the light shift of a lattice that is
not magic, and the dependence of the zero-point energy on the mass, which is the
second-order Doppler shift, of order $10^{-21}$. Since $E_e-E_g=\varepsilon=h\nu_0$, with $\nu_0$ the free-atom clock frequency,
\begin{equation}
\delta\nu\equiv\nu_{n+1}-\nu_n=\nue-\nug=\nu_0\,\frac{gd}{c^2}.
\label{eq:identity}
\end{equation}
The equality between the carrier shift and the difference of Bloch spacings follows by subtracting the four level energies in either order. It also holds in the presence of nongravitational shifts. Gravity predicts the individual spacings in Eq.~\eqref{eq:ladder} and hence the value on the right of Eq.~\eqref{eq:identity}. In the uniform-field Hamiltonian these spacings are insensitive to the depth of each periodic potential. Numerical diagonalization with unequal masses and different periodic potentials verifies the translation result \cite{SM}. Related clock-interferometry protocols read the two internal-state phases on coherent paths \cite{Roura2020,Ufrecht,DiPumpo,Paczos}.

\emph{Rest energy and recoil.}---In a uniform weak field, let $\nu_B=\nug$ and $m=m_g$. Equations~\eqref{eq:ladder} and \eqref{eq:identity} give
\begin{equation}
 R=\frac{\nu_B}{\delta\nu/\nu_0}=\frac{mc^2}{h},\label{eq:R}
\end{equation}
\begin{equation}
 K=\frac{\nu_B}{\delta\nu}=\frac{mc^2}{h\nu_0}=\frac{\nu_0}{2\nu_r},
 \label{eq:K}
\end{equation}
where $\nu_r=h\nu_0^2/(2mc^2)$ is the clock-photon recoil frequency \cite{Hu2017}. The factor $gd/c^2$, including the vertical projection of a tilted lattice period, is common to both shifts. For the $698$~nm line of $^{87}$Sr, $K=4.5605\times10^{10}$; for $^{171}$Yb, $K=7.43\times10^{10}$. A comparison with a recoil determination gives the gravitational ratio an independent benchmark. The ladder spacing alone is $mc^2/h$ times an unknown $x$; the line supplies $x$. At leading order Eqs.~\eqref{eq:R} and \eqref{eq:K} restate that weight is $mg$ and that the redshift is $g\Delta z/c^2$. What the lattice adds is that both are frequencies of the same atom over the same counted sites, so that $g$, the height and the lattice period drop out exactly. Equation~\eqref{eq:lever} below states what survives, and the next paragraph shows that the result holds to all orders for universal coupling and identical, localized traps.

\emph{Local energy in a static field.}---Write the metric as $\dd s^2=-N^2c^2\dd t^2+\gamma_{ij}\dd x^i\dd x^j$. A stationary system localized at site $j$ with local energy $M_ac^2$ has laboratory energy $N_j M_ac^2$ under universal coupling \cite{Tolman,Will}. If local trapping conditions are the same at all sites, $M_a$ includes the same motional and trapping contribution at each site. The sum of the ground-state spacings over an interval is then $M_gc^2(N_{n+\Delta n}-N_n)/h$. The carrier difference contains exactly the same lapse difference multiplied by $(M_e-M_g)c^2/h$. Thus, for a nonzero redshift,
\[
 K_{\rm trap}=\frac{M_g}{M_e-M_g},\qquad
 \nu_n^{\rm loc}K_{\rm trap}=\frac{M_gc^2}{h},
\]
where $\nu_n^{\rm loc}=\nu_n/N_n$. This result also applies to unequal site spacings and nonuniform fields under the stated localization assumptions; the derivation is given in the Supplemental Material \cite{SM}. Beyond Eq.~(3) of Ref.~\cite{Chu2025}, this static-field result and the error formula below establish when the measurement works and how a discrepancy is to be interpreted. A free-atom recoil benchmark evaluated at the local carrier measures $mc^2/(h\nu_n^{\rm loc})$. Its conversion to $K_{\rm trap}$ includes the factor $M_g/m$ \cite{SM}. Finite wave packets can sample different effective heights. The largest example considered in the Supplemental Material gives a fractional effect of about $5\times10^{-11}$ or smaller in Earth's field, well below the experimental uncertainties discussed here \cite{SM}.

\emph{What the ratio tests.}---Suppose the two states have gravitational couplings $1+\eta_a$ so that $h\nu_B^{(a)}=(1+\eta_a)M_ac^2x$. Also allow an upward nongravitational force $F$ on the ground state, averaged over the interval, and a residual nongravitational fractional carrier shift $\Delta y$ between its endpoints. To first order \cite{SM},
\begin{equation}
\frac{K_{\rm meas}}{K_{\rm trap}}-1
=-(K_{\rm trap}+1)(\eta_e-\eta_g)-\frac{F}{M_gg}
-\frac{\Delta y}{\Delta n\,x}.
\label{eq:lever}
\end{equation}
A common coupling cancels. With an independent mass or recoil reference, the ratio tests the differential coupling of two internal states in a common potential \cite{Nordtvedt,WolfCQG}. A dual matter-wave interferometer on the two Sr clock states has recently bounded their differential free-fall acceleration at $10^{-5}$ \cite{Li2026}. Within this energy-conserving model a fractional uncertainty of $10^{-3}$ in $K$ corresponds to about $2\times10^{-14}$ in $\eta_e-\eta_g$. Separated Sr clocks have tested the redshift with a one-standard-deviation uncertainty of $9.1\times10^{-5}$ against an independent potential reference \cite{Takamoto}. Such a test constrains the anomaly $\eta_g+(K_{\rm trap}+1)(\eta_e-\eta_g)$ of the clock line, with the couplings defined relative to that reference; its conversion to $\eta_e-\eta_g$ alone is conditional \cite{SM}. The ratio is not offered as a more stringent redshift test; its value is that the potential difference is counted in lattice sites and weighed by the atoms that carry the clock. No height measurement, local acceleration or geodetic potential enters, and in principle the comparison can be made even within a single millimeter-scale sample \cite{Bothwell}, where no independent leveling exists. The precision reached there, $7.6\times10^{-21}$, was obtained between regions effectively about 0.4~mm apart, where it corresponds to a statistical $\delta K/K\approx0.17$; a 1~mm comparison that retained it would give $0.07$. Conversely, a measured $K$ compared with the value from the clock-photon recoil checks, without any height survey, the combined consistency of the Bloch and clock measurements: under universal coupling, a discrepancy measures $F/(M_gg)+\Delta y/(\Delta n\,x)$ in Eq.~\eqref{eq:lever}, and assigning it to the clock gradient alone requires independent control of the forces on the atoms. If a model assigns the transition an independent redshift anomaly $\alpha$, the measured combination becomes $(1+\eta_g)/(1+\alpha)$ \cite{SM}.

\emph{Reading the two spectra.}---The clock laser resolves the carrier $\ket{g,n}\to\ket{e,n}$ and the site-changing sidebands in a shallow vertical lattice \cite{LemondeWolf,Aeppli2022,Kim2025}. The ensembles can be separated by translating the lattice with a controlled frequency offset $\delta\nu_L$ between its counterpropagating beams. The displacement in sites is $\Delta n=\int\delta\nu_L\,\dd t$, subject to loading reproducibility \cite{Zheng2022}. Synchronous differential spectroscopy then gives $\delta\nu_{\Delta n}$ \cite{Zheng2023}. Ground-state resonant tunneling gives the Bloch frequency directly \cite{Poli,Tarallo}. Warfield \emph{et al.} reported simultaneous clock and gravimetry readout from motional sidebands in a Sr lattice \cite{Warfield}. To form Eq.~\eqref{eq:Kmeas} that measurement also requires the carrier difference between the two heights. A sideband referenced to the carrier of its initial site measures the excited-state spacing. Using this spacing over the same interval gives $K_{\rm trap}+1$, so the ground-state estimator requires subtracting one.

At a nominal $g=9.80~{\rm m\,s^{-2}}$ and lattice wavelength $813.428$~nm, $^{87}$Sr gives $\nu_B=868.1$~Hz and $\delta\nu=1.90\times10^{-8}$~Hz per site. A centimeter spans $2.46\times10^4$ sites and gives a carrier difference of $0.47$~mHz. A $10^{-3}$ fractional determination at this baseline allocates at most $0.87$~Hz to the Bloch spacing or $0.47~\mu$Hz to the differential carrier if either uncertainty dominates.

\begin{table}[bt]
\caption{\label{tab:budget}Projected fractional uncertainties in $K$ for a 1~cm $^{87}$Sr array. The first six rows use the clock-gradient budget of Ref.~\cite{Zheng2023}, with the probe and dc Stark terms combined in one row. The site-count and force entries are illustrative estimates. A shift proportional to $L$ gives a baseline-independent fractional bias. Each entry is derived in the Supplemental Material \cite{SM}.}
\begin{ruledtabular}
\begin{tabular}{lccl}
effect & term & $\delta K/K$ & control\\
\hline
blackbody gradient & $\Delta y\propto L$ & 0.14 & thermal control\\
light-shift gradient & $\Delta y\propto L$ & 0.11 & depth extrapolation\\
Zeeman gradient & $\Delta y\propto L$ & 0.09 & null $\partial_zB$\\
density shift & $\Delta y$ & 0.09 & magic depth\\
probe and dc Stark & $\Delta y$ & 0.05 & vary probe power\\
ellipse fitting & $\Delta y$ & 0.05 & calibrate estimator\\
site count ($\pm10$) & $\Delta n$ & $4\times10^{-4}$ & longer $L$\\
dipole force & $F$ & $2\times10^{-5}$ & straddle the focus\\
\multicolumn{2}{l}{clock systematic subtotal} & 0.23 & $\times230$ for $10^{-3}$\\
\end{tabular}
\end{ruledtabular}
\end{table}

Zheng \emph{et al.} measured a corrected clock gradient of $[-12.4\pm0.7_{\rm stat}\pm2.5_{\rm sys}]\times10^{-19}/{\rm cm}$ against the expected $-10.9\times10^{-19}/{\rm cm}$ \cite{Zheng2023}. Combining its magnitude with a \emph{calculated} Bloch spacing gives the illustrative value $K=(4.0\pm0.8)\times10^{10}$ by first-order propagation. The $21\%$ relative uncertainty shows the scale accessible to a first joint run. An experimental determination of rest energy requires recording the numerator independently on the same interval.

\emph{A first experiment.}---A concrete first run uses one vertical $^{87}$Sr lattice at a depth where the neighbor-site transitions are resolved \cite{Bothwell}, with two ensembles loaded by lattice translation about $2.46\times10^4$ sites (1~cm) apart, straddling the focus at $-4$ and $+6$~mm. Each cycle interleaves, on the same two ensembles and without moving the lattice, a synchronous differential comparison of the two carriers, which gives $\delta\nu_{\Delta n}$, and spectroscopy of the transitions $\ket{g,n}\to\ket{e,n\pm1}$ of each ensemble, whose half-splitting gives $\nu_B^{(e)}$ at each end. From the four endpoint energies, exactly, $K_{\rm meas}=\Delta n\,\bar\nu_B^{(e)}/\delta\nu_{\Delta n}-1$, with $\bar\nu_B^{(e)}$ the interval mean of the excited-state spacing. Averaging the two endpoint readings estimates that mean, exactly for a linear profile; for the lattice-envelope force of Table~\ref{tab:budget} it changes the ratio by $1.4\times10^{-6}$. Interleaving suppresses slow drifts of depth and field common to both readouts, and in situ imaging before and after each block verifies that both interrogations sample the same ensemble positions \cite{Bothwell,Zheng2022}. With the published clock budget this run determines $K$ to about $20\%$. Hz-level precision on the sideband spacing, which is $2\nu_B^{(e)}\approx1.74$~kHz, makes the Bloch contribution negligible, and if the differential comparison reaches the instability of Ref.~\cite{Kim2025}, the statistical part reaches that level within minutes.

\emph{Separating clock gradients from gravity.}---A clock shift proportional to height survives division by the gravitational redshift, even when the baseline is varied. For the centimeter array, the blackbody, lattice-light and second-order Zeeman gradient uncertainties together are $20\%$ of the expected signal. All seven clock terms in quadrature give $23\%$ (Table~\ref{tab:budget}). In a joint run the two spectra can be recorded at several trap depths, with the viewport temperature difference monitored and the field at each ensemble determined from the Zeeman splitting. Deliberate variations in depth, temperature difference and magnetic gradient calibrate their separate contributions to the carrier slope \cite{Zheng2023}. Depth changes can shift both spectra through the axial dipole force and the differential light shift. Their covariance belongs in the uncertainty of the ratio \cite{SM}.

At $1\%$ the entire uncertainty allowance is $1.09\times10^{-20}/{\rm cm}$. The blackbody uncertainty alone must fall at least fourteenfold from its published value. Giving it one of five equal shares in quadrature requires a room-temperature viewport-difference uncertainty of about $1.2$~mK for the published thermal response. At $10^{-3}$ the corresponding allowance is $0.12$~mK. Cooling reduces the thermal sensitivity \cite{Ushijima}. Other contributions can be reduced by balancing the atom numbers, operating at a depth that suppresses collision shifts \cite{Aeppli2024}, and centering the two ensembles about the lattice focus. The separate statistical requirement scales as $\sigma_y c^2/(gL)$. If a 10~cm differential comparison sustains the ensemble instability of Ref.~\cite{Kim2025}, $1.5\times10^{-18}/\sqrt{\tau/{\rm s}}$, it reaches a statistical uncertainty of $10^{-3}$ in about five hours.

For a coherent atom held at both heights, the same frequencies appear as a matter-wave fringe and a clock beat \cite{Zych2011,Roura2020,Paczos}. The ground-state component accumulates $K$ cycles between successive visibility revivals \cite{SM}. The spectroscopy proposed here obtains that ratio from separate ensembles. Its experimental signature is agreement of the independently measured gravitational ratio with the recoil benchmark after the trapping correction. The atom's optical transition then calibrates the potential difference used to weigh its ground-state rest energy. Gravity does not make the Compton oscillation readable; it makes reading it unnecessary.

%% =====================================================================
%% Supplemental Material
%% =====================================================================
%\clearpage
\vskip3.0cm
\onecolumngrid
\setcounter{equation}{0}
\setcounter{table}{0}
\setcounter{figure}{0}
\setcounter{section}{0}
\renewcommand{\theequation}{S\arabic{equation}}
\renewcommand{\thetable}{S\arabic{table}}
\renewcommand{\thefigure}{S\arabic{figure}}
\renewcommand{\thesection}{S\arabic{section}}
\setcounter{secnumdepth}{1}

\begin{center}
{\large\bfseries Supplemental Material for ``Weighing an Atom's Rest Energy with Its Own Clock''}\\[10pt]
G.~Baris~Bagci,$^{1}$ Adil~Patel,$^{1}$ and Thomas~Oikonomou$^{2}$\\[4pt]
{\small\itshape $^{1}$Department of Physics, Mersin University, 33343 Mersin, T\"urkiye\\
$^{2}$Institute of Nanoscience and Nanotechnology, National Center for Scientific Research ``Demokritos,'' 15341 Agia Paraskevi, Athens, Greece}
\end{center}
\vspace{6pt}
Equations (1)--(8) refer to the Letter.

\emph{Code availability.} All calculations of the Letter and of this Supplemental Material, and Fig.~1, are reproduced by the Jupyter notebook \texttt{redshift\_bloch\_checks.ipynb}, available at \href{https://github.com/thomasoikonomou1/Weighing-an-Atom-s-Rest-Energy-with-Its-Own-Clock}{https://github.com/thomasoikonomou1/Weighing-an-Atom-s-Rest-Energy-with-Its-Own-Clock} \cite{Code}. It requires NumPy, SciPy, SymPy, mpmath and Matplotlib and runs in a few minutes. It checks the frequency scales, tests the two ladder spacings by diagonalization, and evaluates the static-field ratio, the error formula, the finite-packet terms and the error-budget examples below, in 271 automated checks.

\section{Exactness of the ratio}

\emph{Setting.} Let the laboratory be static, with metric
\begin{equation}
\dd s^2=-N(\bm x)^2c^2\dd t^2+\gamma_{ij}(\bm x)\,\dd x^i\dd x^j ,
\end{equation}
where $t$ is the Killing time and $N$ the lapse. The clock defining laboratory frequencies
sits where $N=1$. The atom is held at sites $n$ with centers $\bm x_n$ and lapse values
$N_n\equiv N(\bm x_n)$. Nothing is assumed about the dependence of $N$ on position (any
strength of the field, any gradient or curvature) or about the positions of the sites
(uniform or not).

\emph{Assumptions.}
(U) Universality. Every form of internal energy couples to gravity in the same way, so
that the Killing energy of a stationary system localized at $\bm x_n$ is $N_n$ times the
energy measured there by a static observer. For a point-like system this is the
redshift of energy, $E=-p_\mu\xi^\mu=N\,E_{\rm loc}$, with $\xi=\partial_t$ the Killing
vector \cite{Tolman}; that it holds for every internal degree of freedom is the Einstein
equivalence principle \cite{Will}.
(L) Local identity. The trapped atom in internal state $a$ has the same local energy at
every site, $E^{\rm loc}_{a,n}=M_ac^2$. $M_ac^2$ contains the rest energy of the state and
its motional and trapping energies (zero-point motion, light shift of the lattice) as
measured locally.
(P) Localization. Both internal states sample the lapse at the same reference position
$\bm x_n$ of site $n$, so their Killing energies factorize as in Eq.~\eqref{eq:Ean}.
Section~S2 treats finite wave packets whose centroids can differ.

\emph{Statement.} Under (U), (L) and (P), the energies of the trapped states are
\begin{equation}
E_{a,n}=N_n\,M_ac^2 .
\label{eq:Ean}
\end{equation}
For adjacent sites with a nonzero lapse difference, define $h\nu_B^{(a)}=E_{a,n+1}-E_{a,n}$, $h\nu_n=E_{e,n}-E_{g,n}$ and
$\delta\nu=\nu_{n+1}-\nu_n$. Then, exactly,
\begin{align}
&\delta\nu=\nue-\nug ,\label{eq:id}\\
&K_{\rm trap}\equiv\frac{\nug}{\delta\nu}=\frac{M_g}{M_e-M_g},\qquad
\frac{\nue}{\delta\nu}=K_{\rm trap}+1,\qquad
R_n\equiv\nu_nK_{\rm trap}=N_n\,\frac{M_gc^2}{h}.\label{eq:KR}
\end{align}
The same holds between any two sites, bottom and top, if $\nug$ is replaced by
$(E_{g,{\rm top}}-E_{g,{\rm bot}})/h$, the sum of the Bloch frequencies of the sites in
between, and $\delta\nu$ by $\nu_{\rm top}-\nu_{\rm bot}$. Here $\nu_n$ is the carrier measured in
laboratory time and $\nu_n^{\rm loc}=\nu_n/N_n$ the same carrier read on a clock at site $n$, so
that $K_{\rm trap}=M_gc^2/h\nu_n^{\rm loc}$; $R_n=M_gc^2/h$, the ground-state rest energy of the trapped atom over $h$,
when the reference clock sits at site $n$ ($N_n=1$).

\emph{Proof.} Equation~\eqref{eq:id} is an identity: both sides equal
$(E_{e,n+1}-E_{g,n+1}-E_{e,n}+E_{g,n})/h$, whatever the energies. Inserting
\eqref{eq:Ean}, $h\nu_B^{(a)}=(N_{n+1}-N_n)M_ac^2$ and $h\,\delta\nu=(N_{n+1}-N_n)(M_e-M_g)c^2$;
the factor $N_{n+1}-N_n$ cancels in the ratios, and $\nu_n=N_n(M_e-M_g)c^2/h$ gives $R$. For
two arbitrary sites the same factor is $N_{\rm top}-N_{\rm bot}$. \hfill$\square$

\emph{Scope.} The exact cancellation follows from the factorization \eqref{eq:Ean}, $E_{a,n}=N_nM_ac^2$. ``Any static field'' in the Letter means any lapse profile and any site spacing for which (U), (L) and (P) give this factorization; Sec.~S2 treats the corrections when they do not hold exactly.

\emph{Remarks.} (i) In a uniform weak field, $N=1+gz/c^2$, sites a distance $d$ apart, Eq.~\eqref{eq:Ean}
gives a ladder of spacing $M_agd$: Eq.~(4) of the Letter with $m_a\to M_a$. The terms of
order $(gz/c^2)\times$(kinetic and trapping energy) that the expansion behind Eq.~(2) drops
are therefore not errors; they are part of $M_ac^2$, and $M_g$ differs from $m$ by a
relative $\langle E_{\rm kin}+V\rangle/mc^2\approx2\times10^{-21}$ for $10$ recoil energies.
Likewise $(M_e-M_g)c^2$ is the locally measured line energy, light shift included, so the
$\nu_n$ that enters $R$ is the measured line frequency. (ii) Neither the lattice period nor
its uniformity enters: the sites need only be identical locally. (iii) A sideband
$\ket{g,n}\to\ket{e,n\pm1}$ lies at $\nu_n\pm\nue$, so the sideband spacing measures $\nue$,
and $\nue/\delta\nu=K_{\rm trap}+1$; the difference is $2\times10^{-11}$ of $K_{\rm trap}$. A protocol based on
sidebands therefore subtracts $1$, or references the sideband $\ket{g,n+1}\to\ket{e,n}$, at
$\nu_n-\nug$, to the carrier of its final site $n$; Bloch oscillations or resonant tunneling
of ground-state atoms give $\nug$ directly.
(iv) The identity of the leading-order ladder theorem, $T_dH_aT_d^\dagger=H_a-m_agd$, holds
for the complex energies of the Wannier--Stark resonances as well, so tunneling broadens
the rungs without changing their spacing.

\section{When the statement fails}

In the finite-width and error formulas below, $K$ denotes the ideal trapped-state ratio
$K_{\rm trap}=M_g/(M_e-M_g)$.

\emph{Finite extent (P).} Use the optical minimum $z_j$ as the common reference for both
internal states at site $j$. For $u=z-z_j$ write $\mu_a=\langle u\rangle_a$ and
$Q_a=\langle u^2\rangle_a=\sigma_a^2+\mu_a^2$. Approximate the energy shift by averaging
the lapse over a translated, unperturbed packet in each ladder. This is first-order perturbation
theory for the coupling of the dominant rest energy to a weak variation of the potential.
The moments may differ between states and are taken to be site independent. To second
order in the packet coordinate, $\langle N\rangle_{a,j}=N_j+\mu_a N'_j+Q_a N''_j/2+\cdots$.
Let $\Delta f=f_{\rm top}-f_{\rm bot}$. Substituting these averages into the numerator and
denominator of Eq.~(1) and expanding their ratio gives
\begin{equation}
\frac{K_{\rm meas}}{K}-1\simeq
-(K+1)\left[(\mu_e-\mu_g)\frac{\Delta N'}{\Delta N}
+\frac{Q_e-Q_g}{2}\frac{\Delta N''}{\Delta N}\right].
\label{eq:width}
\end{equation}
Common moments cancel. For a short baseline the two lapse ratios approach $N''/N'$ and
$N'''/N'$. A linear lapse gives zero in both terms. A constant gravity gradient can
give a centroid contribution even when the variance contribution vanishes. For packets
with a common centroid, taking that centroid as the site coordinate recovers the
width-only result $-(K+1)(\sigma_e^2-\sigma_g^2)N'''/(2N')$.

For an inverse-square Earth field, $|N''/N'|\simeq2/R_\oplus$ and
$N'''/N'\simeq6/R_\oplus^2=1.5\times10^{-13}\ {\rm m}^{-2}$. We diagonalize
the $813$~nm sinusoidal lattice for $^{87}$Sr with $mgd\simeq0.25E_r$. For the lowest
Wannier--Stark ladder at $U_0/E_r=5,10,15$, the widths are $170,73,53$~nm and the
logarithmic derivatives $\partial\ln\sigma^2/\partial\ln U_0$ are $-2.3,-2.1,-1.1$.
A harmonic well at $15E_r$ gives $47$~nm and a slope of $-1/2$ because it omits
tunneling into adjacent sites. Referenced to the optical minimum, the corresponding
$\partial\mu/\partial\ln U_0$ are about $4.4,1.15,0.60$~nm. The notebook also checks
the centroid term by adding a quadratic potential and differencing the two computed
ladder spacings.

For scale, assume a fractional depth mismatch
$|\Delta U_0|/U_0=h\nu_0\,10^{-16}/(15E_r)\simeq8.2\times10^{-7}$
at all three depths. This treats the example line shift as a differential potential
depth proportional to intensity. The centered variance terms alone then have magnitudes
$2\times10^{-22},3\times10^{-23},8\times10^{-24}$, respectively. The same mismatch gives
centroid contributions of about $5\times10^{-11},1.4\times10^{-11},7\times10^{-12}$ in the
same order. These
estimates assume a common optical phase for the two potentials. A relative displacement
of their minima would enter directly through $\mu_e-\mu_g$ in Eq.~\eqref{eq:width}.

The local carrier also samples both packets. Writing $R_{\rm meas}=\nu_{n,{\rm meas}}K_{\rm meas}$
and $R_n=N_nM_gc^2/h$, its additional fractional contribution is
\begin{equation}
\frac{R_{\rm meas}-R_n}{R_n}-\frac{K_{\rm meas}-K}{K}
\simeq \frac{N'_n}{N_n}\big[\mu_g+(K+1)(\mu_e-\mu_g)\big]
+\frac{N''_n}{2N_n}\big[Q_g+(K+1)(Q_e-Q_g)\big].
\end{equation}
The carrier samples the common displacement as well as the displacement difference.
If the common centroid defines the site and the widths coincide, only
$N''_n\sigma_g^2/(2N_n)$ remains, about $5\times10^{-38}$ in magnitude at $15E_r$.

\emph{Trapped versus free values.} Write $M_ac^2=m_ac^2+u_a$, with $u_a$ the local motional and
trapping energy. Then
\begin{equation}
\frac{K_{\rm trap}}{K_{\rm free}}=\frac{1+u_g/mc^2}{1+(u_e-u_g)/h\nu_0}\simeq1+\frac{u_g}{mc^2}-\frac{u_e-u_g}{h\nu_0},\qquad K_{\rm free}\equiv\frac{mc^2}{h\nu_0}.
\end{equation}
The numerator correction is $\approx2\times10^{-21}$. The denominator correction is the fractional differential light
shift of the line, small in a magic lattice and potentially appreciable in a non-magic one. It is absorbed by using the locally measured carrier $\nu_n^{\rm loc}=\nu_n/N_n$:
$K_{\rm trap}=M_gc^2/h\nu_n^{\rm loc}$ exactly, a free-atom recoil benchmark evaluated at the
same local frequency gives $\nu_n^{\rm loc}/2\nu_r(\nu_n^{\rm loc})=mc^2/h\nu_n^{\rm loc}$, and the
ratio of the two is $M_g/m=1+u_g/mc^2$.

\emph{Local identity (L).} The lattice light has a fixed Killing frequency, so its local
frequency, and with it the local trap, changes with height: by $\nu_Lgz/c^2=4.0\times10^{-4}$~Hz
per centimeter of height. This changes the trapping energy by a relative $10^{-18}$ per
centimeter and the light shift as a detuning of $4\times10^{-4}$~Hz would; both are
negligible. The relevant violations of (L) are the laboratory ones: forces other than gravity
and site-dependent shifts of the line.

\emph{Error formula.} Take a uniform field, $N_n=1+nx$, let the internal states couple to it
with strengths $1+\eta_a$ (violating (U)), and let site-dependent local energies $w_{a,n}$ be
added (violating (L)):
\begin{equation}
E_{a,n}=\big[1+(1+\eta_a)\,n\,x\big]M_ac^2+w_{a,n}.
\end{equation}
Let $L=\Delta n\,d$ and define the upward interval-mean force $F$ by
$w_{g,\Delta n}-w_{g,0}=-FL$. The two carrier shifts can contain a nongravitational
difference $\Delta y\,(M_e-M_g)c^2=(w_{e,\Delta n}-w_{g,\Delta n})-(w_{e,0}-w_{g,0})$.
In Eq.~(1) the numerator sums the actual ground-state spacings over the interval.
Expanding around universal coupling, $F=0$ and $\Delta y=0$, gives
\begin{equation}
\frac{K_{\rm meas}}{K_{\rm trap}}-1=-(K_{\rm trap}+1)(\eta_e-\eta_g)-\frac{F}{M_gg}-\frac{\Delta y}{\Delta n\,x},
\label{eq:Slever}
\end{equation}
which yields Eq.~(8) of the Letter. A site-count error $\delta(\Delta n)$ adds
$\delta(\Delta n)/\Delta n$ when the numerator is obtained from a measured mean spacing.
Since $\Delta n\,x=gL/c^2$, a residual clock shift $\Delta y$ proportional to $L$ gives
the same fractional bias at every baseline. Alternatively, if the line has an independent
redshift parameter $\alpha$, then in the absence of other shifts
$K_{\rm meas}/K_{\rm trap}=(1+\eta_g)/(1+\alpha)$. One ratio measures this combination.

\emph{Relation to external-potential redshift tests.} A comparison of separated clocks against an independent potential reference constrains the anomaly of the clock line, $\alpha=\eta_g+(K+1)(\eta_e-\eta_g)$, with the couplings defined relative to that reference. The ratio $K_{\rm meas}$ is instead insensitive to a common coupling. The two therefore test different combinations. Ref.~\cite{Takamoto} reports $\alpha=(1.4\pm9.1)\times10^{-5}$. Only if the ground-state coupling is fixed relative to the potential reference ($\eta_g=0$) does this correspond to a one-standard-deviation sensitivity to the coupling difference of $9.1\times10^{-5}/(K+1)=2.0\times10^{-15}$.

For a joint run define $C=\Delta n\,\bar\nu_B$ and $D=\nu_{\rm top}-\nu_{\rm bot}$.
Linear propagation gives the relative standard uncertainty
\[
\frac{u^2(K_{\rm meas})}{K_{\rm meas}^2}
=\frac{u^2(C)}{C^2}+\frac{u^2(D)}{D^2}
-2\,\frac{{\rm cov}(C,D)}{CD}.
\]
A depth scan can move both the ground-state spacing and the carrier gradient.
A joint fit can propagate the fitted slopes and the uncertainty of their intercepts
through this expression. Independent variation of depth, magnetic gradient and viewport
temperature difference is needed to distinguish their effects from the redshift.

\section{Error budget}

Table~\ref{tab:S1} uses the corrected uncertainties from the 1~cm strontium array of
Ref.~\cite{Zheng2023}. For a common comparison scale we divide each uncertainty by the
expected signal $g/c^2=1.090\times10^{-18}$/cm. Entries below the clock total describe
the additional measurements or modeling needed for the proposed ratio.

\begin{table}[htbp]
\caption{\label{tab:S1}Uncertainty contributions at 1~cm. Clock uncertainties are in
units of $10^{-19}$/cm. The lower rows are example magnitudes for the stated geometry
and lattice conditions. The temperature and calibration targets in the text give an
illustrative allocation for a future experiment.}
\begin{ruledtabular}
\small
\begin{tabular}{llcl}
Effect & Clock uncertainty & Fraction of $K$ & Control or assumption\\
\hline
Blackbody gradient & 1.5 & 0.14 & Control viewport temperatures\\
Lattice light-shift gradient & 1.2 & 0.11 & Measure depth dependence\\
Second-order Zeeman gradient & 1.0 & 0.09 & Measure $B$ at each ensemble\\
Density shift & 1.0 & 0.09 & Balance populations or use magic depth\\
Probe Stark shift & 0.5 & 0.05 & Vary probe power\\
dc Stark shift & 0.1 & 0.01 & Bound differential fields\\
Ellipse-fitting bias & 0.5 & 0.05 & Calibrate estimator\\
Clock systematic subtotal & 2.5 & 0.23 & Ref.~\cite{Zheng2023}\\
\hline
Site count ($\pm10$ sites) & & $4.1\times10^{-4}$ & Loading reproducibility\\
Dipole force at 1~cm from focus & & $1.9\times10^{-4}$ & $100~\mu$m waist, $10E_r$\\
Dipole force, straddling focus & & $2.1\times10^{-5}$ & Interval mean, 1~mm midpoint offset\\
Magnetic force ($m_F=5/2$) & & $3.3\times10^{-8}$ & Compare opposite $m_F$\\
Gravity gradient, one end & & $1.6\times10^{-9}$ & Use the interval mean\\
Packet centroids & & $\lesssim5\times10^{-11}$ & Common-phase lattice model in Sec.~S2\\
Centered variance contribution & & $\sim2\times10^{-22}$ or less & Same model, $5$, $10$, $15E_r$\\
\end{tabular}
\end{ruledtabular}
\end{table}

\emph{Gradient-type terms.} For these $\Delta y\propto L$ and $\delta K/K$ does not fall with
the baseline; in quadrature they amount to $2.2\times10^{-19}$/cm, $\delta K/K=0.20$: the
gradient contribution for the apparatus of Ref.~\cite{Zheng2023}, drawn as the horizontal line in Fig.~1(b) of the Letter. The clock systematic subtotal of all seven
terms of Ref.~\cite{Zheng2023}, $2.5\times10^{-19}$/cm, corresponds to $\delta K/K=0.23$ for the
expected signal, consistent with the $21\%$ quoted in the Letter for the measured gradient
($2.6/12.4$). $K$ to $10^{-2}$ requires the total at
$1.09\times10^{-20}$/cm (23 times lower), $K$ to $10^{-3}$ at $1.09\times10^{-21}$/cm (230 times
lower), and $K$ to $10^{-4}$ at $1.09\times10^{-22}$/cm. The same numbers bound any redshift
test with the same apparatus, since $\delta K/K$ and the redshift anomaly $\delta\alpha$ have the
same systematic floor.

\emph{Blackbody radiation.} The measured sensitivity of the fractional frequency gradient
to the temperature difference between the top and bottom viewports is
$-4.2\times10^{-18}$/cm per kelvin \cite{Zheng2023}. The published uncertainty
corresponds to $36$~mK. Even if this term used the entire $1\%$ allowance, it would
have to fall by a factor of $14$. If five independent contributions share the allowance
equally in quadrature, each may contribute $4.9\times10^{-21}$/cm. The blackbody term
then falls by a factor of $31$, requiring a viewport-difference uncertainty of $1.2$~mK.
At a $10^{-3}$ target this becomes $0.12$~mK. The leading radiative sensitivity scales
as $T^3$. Under the same geometric assumptions the $10^{-3}$ allocation corresponds
to $6.4$~mK at $77$~K. Cryogenic lattice clocks have been demonstrated \cite{Ushijima}.

\emph{Lattice light shift.} Ref.~\cite{Zheng2023} finds a residual light-shift gradient of
$-8.0(1.1)\times10^{-20}$ per recoil energy per cm, $1.2\times10^{-18}$/cm at their $15$ recoil
energies: as large as the redshift itself ($1.10$ times). It is linear in the depth and is
estimated from a depth scan. The zero-depth intercept retains the redshift. At a $10^{-3}$ target,
an equal quadrature share for uncertainty in the light-shift correction is $4.9\times10^{-22}$/cm. The part due to
the different depths of the two ensembles on the Gaussian envelope cancels to first order
when the ensembles straddle the focus.

\emph{Second-order Zeeman shift.} The correction, $-95.3(1.0)\times10^{-19}$/cm for a field
gradient of about $1.5$~mG/cm \cite{Zheng2023}, is proportional to $B\,\partial_zB$. It must be
known to $5\times10^{-5}$, or the gradient nulled twentyfold (to $75~\mu$G/cm) and the
correction known to $10^{-3}$. The field at each ensemble is read on the first-order Zeeman
splitting of the clock line.

\emph{Density shift.} The differential shift is $-0.7(1)\times10^{-19}$ per $100$ atoms of
number imbalance \cite{Zheng2023}, i.e.\ $7\times10^{-22}$ per atom; it does not grow with
the separation. For the same $10^{-3}$ allocation, the uncertainty in the corrected mean imbalance must be
below $0.7$ atoms at 1~cm or $7$ atoms at 10~cm for this coefficient. Another approach
suppresses the collision shift by choosing the lattice depth, as demonstrated in
Ref.~\cite{Aeppli2024}.

\emph{Site count.} The ensembles are loaded at the same place and moved apart by
$\Delta n=\int\delta\nu_L\,\dd t$ sites; an uncertainty of $\pm10$ sites ($4~\mu$m) in the
reproducibility of the loading gives $4.1\times10^{-4}$ at 1~cm and $4.1\times10^{-5}$ at 10~cm.

\emph{Forces on the Bloch frequency.} The axial dipole force of the lattice envelope,
$U_0\cdot2z/z_R^2/(1+z^2/z_R^2)^2$ with $z_R=\pi w_0^2/\lambda_L$, shifts $\nu_B$ by
$(d/h)|\partial_zU|$: $1.9\times10^{-4}$ of $\nu_B$ one centimeter from a $100~\mu$m focus at
$10$ recoil energies, $4.8\times10^{-6}$ for a $260~\mu$m waist. It is linear in the depth.
For two ensembles at $z=-4$ and $+6$~mm relative to the focus, the endpoint mean has
magnitude $2.0\times10^{-5}$ of the weight. The actual interval mean is
$|U(+6\,{\rm mm})-U(-4\,{\rm mm})|/(mgL)=2.1\times10^{-5}$, with
$U(z)=-U_0/(1+z^2/z_R^2)$. Both vanish by symmetry when the midpoint coincides
with the focus. The
magnetic force on $m_F=5/2$ ($185$~Hz/G per $m_F$ in the ground state) in a $1.5$~mG/cm
gradient is $3.3\times10^{-8}$ of $mg$ and opposite for $-m_F$. The free-air gravity gradient
makes $\nu_B$ at one end differ from its mean over the baseline by $1.6\times10^{-9}$ per cm;
averaging both ends removes it, exactly for a linear profile, since the mean of $g_0+\Gamma z$ over the baseline is the mean of its end values. The estimator of the Letter, $\Delta n\,\bar\nu_B=\sum_j\nu_{B,j}$, needs this interval mean, not a single reading.

\emph{Statistics.} When the carrier comparison dominates, $u(K)/K=\sigma_y c^2/(gL)$.
For $\sigma_y=10^{-21}$ this is $9.2\times10^{-4}$ at 1~cm and $9.2\times10^{-5}$ at
10~cm. If a differential comparison at 10~cm sustains
$1.5\times10^{-18}/\sqrt{\tau/{\rm s}}$ \cite{Kim2025} with white frequency noise,
$10^{-3}$ statistical precision takes $5.3$~h and $10^{-4}$ takes $22$~days.

\emph{Staged program.} The first measurement requires recording an independent
ground-state spacing together with the carrier gradient. If the Bloch and site-count
uncertainties are small, the published clock budget projects roughly $20\%$ precision.
For $1\%$, the 1~cm clock budget must fall about 23-fold. The temperature, light-shift
and Zeeman gradients need separate calibration. Even if the other four clock terms are
fixed differential shifts as the baseline grows, their combined fractional contribution
alone would be $1.1\%$ at 10~cm and $0.38\%$ at 30~cm. These are extrapolations of the
1~cm budget; they hold only if those shifts actually stay fixed as the separation grows, which must be checked in the apparatus. For $10^{-3}$, thermal control and density-shift suppression become more
stringent. Five equal systematic allowances in quadrature exhaust the target. A total
uncertainty at that level must also accommodate the measured statistics, numerator
uncertainty and any correlations.

\section{Revivals of composite internal clocks}

In a coherent two-path experiment the arms accumulate proper times differing by
$\Delta\tau$. Tracing out an internal clock with populations $p_k$ on levels $E_k$
multiplies the path coherence by $\mathcal A(\Delta\tau)=\sum_kp_k e^{-iE_k\Delta\tau/\hbar}$.
For equally weighted clock states the magnitude revives at $\Delta\tau=h/(E_e-E_g)$.
Over that interval the ground component accumulates $E_g/(E_e-E_g)$ phase cycles.
Measurement of the spectroscopic ratio in Eq.~(1) requires only the separate ensembles.

\emph{Identical clocks.} For $N_c$ independent two-level clocks in $(\ket g+\ket e)/\sqrt2$,
$|\mathcal A|=|\cos\theta|^{N_c}$ with $\theta=\pi\varepsilon\Delta\tau/h$. Near a revival,
$\theta=j\pi+u$, $|\mathcal A|\simeq e^{-N_cu^2/2}$: the high-visibility peak has a width
$\propto N_c^{-1/2}$, which is the faster decoherence, while the revivals stay at
$\Delta\tau=jh/\varepsilon$ for every $N_c$ \cite{Pikovski}.

\emph{Commensurate gaps.} If all occupied gaps are integer multiples of $\varepsilon_*$, their
greatest common divisor, then $|\mathcal A|=1$ again at $\Delta\tau=h/\varepsilon_*$. This
period can far exceed that of any single constituent: gaps $100\varepsilon_*$ and
$101\varepsilon_*$ first realign at $h/\varepsilon_*$, after $100$ and $101$ cycles. The revival period is that of one
constituent only when every occupied gap is an integer multiple of the smallest, as for
identical clocks, for gaps $\varepsilon_*$ and $2\varepsilon_*$, or for a harmonic mode at any
temperature. Between full revivals the visibility of independent clocks is the product of
their factors, $|\cos100\theta\,\cos101\theta|$ in the example, with
$\theta=\pi\varepsilon_*\Delta\tau/h$. It vanishes within $h/200\varepsilon_*$, returns to
$|\cos\theta|$ at each revival of the first clock, and reaches unity only at $h/\varepsilon_*$.

\emph{Incommensurate gaps.} There is no exact revival, and a statement requires a tolerance
and an observable. Take the visibility and call a return $|\mathcal A|\ge1-\delta$. For two
independent clocks with gaps $\varepsilon_1$ and $\varepsilon_2=r\varepsilon_1$, $r$ irrational,
the visibility of the second at the revivals $\Delta\tau=jh/\varepsilon_1$ of the first is
$|\cos(\pi jr)|$. It exceeds $1-\delta$ when $jr$ lies within $\simeq\sqrt{2\delta}/\pi$ of an
integer. Since the fractional parts of $jr$ are equidistributed, a fraction
$2\sqrt{2\delta}/\pi$ of the revivals qualifies, and the mean wait is about
$\frac{\pi}{2\sqrt{2\delta}}$ revivals. With $n_c$ clocks and independent ratios the conditions
must hold together, and the wait is of order $\big(\frac{\pi}{2\sqrt{2\delta}}\big)^{n_c-1}$
revivals of the first clock, for generic ratios; ratios with unusually good simultaneous
rational approximations return sooner. These are estimates for the visibility. A return of the
full complex amplitude also requires its overall phase to come back within a chosen angular
tolerance, an additional condition that they do not address; recurrences in quantum dynamics
are discussed in Ref.~\cite{HoggHuberman}.


\begin{thebibliography}{99}
\bibitem{deBroglie} L.~de Broglie, Recherches sur la th\'eorie des quanta, Ann. Phys. (Paris), Ser.~10, \textbf{3}, 22 (1925).
\bibitem{Einstein1911} A.~Einstein, \"Uber den Einflu\ss{} der Schwerkraft auf die Ausbreitung des Lichtes, Ann. Phys. (Leipzig) \textbf{35}, 898 (1911).
\bibitem{PoundRebka} R.~V.~Pound and G.~A.~Rebka, Apparent Weight of Photons, Phys. Rev. Lett. \textbf{4}, 337 (1960).
\bibitem{COW} R.~Colella, A.~W.~Overhauser, and S.~A.~Werner, Observation of Gravitationally Induced Quantum Interference, Phys. Rev. Lett. \textbf{34}, 1472 (1975).
\bibitem{MullerNature} H.~M\"uller, A.~Peters, and S.~Chu, A precision measurement of the gravitational redshift by the interference of matter waves, Nature (London) \textbf{463}, 926 (2010).
\bibitem{WolfCQG} P.~Wolf, L.~Blanchet, C.~J.~Bord\'e, S.~Reynaud, C.~Salomon, and C.~Cohen-Tannoudji, Does an atom interferometer test the gravitational redshift at the Compton frequency?, Classical Quantum Gravity \textbf{28}, 145017 (2011).
\bibitem{SinhaSamuel} S.~Sinha and J.~Samuel, Atom interferometry and the gravitational redshift, Classical Quantum Gravity \textbf{28}, 145018 (2011).
\bibitem{PeilEkstrom} S.~Peil and C.~R.~Ekstrom, Analysis of atom-interferometer clocks, Phys. Rev. A \textbf{89}, 014101 (2014).
\bibitem{Hohensee} M.~A.~Hohensee, S.~Chu, A.~Peters, and H.~M\"uller, Equivalence Principle and Gravitational Redshift, Phys. Rev. Lett. \textbf{106}, 151102 (2011).
\bibitem{Schleich} W.~P.~Schleich, D.~M.~Greenberger, and E.~M.~Rasel, Redshift Controversy in Atom Interferometry: Representation Dependence of the Origin of Phase Shift, Phys. Rev. Lett. \textbf{110}, 010401 (2013).
\bibitem{Lan} S.-Y.~Lan, P.-C.~Kuan, B.~Estey, D.~English, J.~M.~Brown, M.~A.~Hohensee, and H.~M\"uller, A clock directly linking time to a particle's mass, Science \textbf{339}, 554 (2013).
\bibitem{Poli} N.~Poli, F.-Y.~Wang, M.~G.~Tarallo, A.~Alberti, M.~Prevedelli, and G.~M.~Tino, Precision Measurement of Gravity with Cold Atoms in an Optical Lattice and Comparison with a Classical Gravimeter, Phys. Rev. Lett. \textbf{106}, 038501 (2011).
\bibitem{Chu2025} A.~Chu, V.~J.~Mart\'inez-Lahuerta, M.~Miklos, K.~Kim, P.~Zoller, K.~Hammerer, J.~Ye, and A.~M.~Rey, Exploring the Dynamical Interplay between Mass-Energy Equivalence, Interactions, and Entanglement in an Optical Lattice Clock, Phys. Rev. Lett. \textbf{134}, 093201 (2025).
\bibitem{Bothwell} T.~Bothwell, C.~J.~Kennedy, A.~Aeppli, D.~Kedar, J.~M.~Robinson, E.~Oelker, A.~Staron, and J.~Ye, Resolving the gravitational redshift across a millimetre-scale atomic sample, Nature (London) \textbf{602}, 420 (2022).
\bibitem{Warfield} W.~Warfield, A.~Aeppli, K.~Zhou, J.~Ye, and K.~Kim, Simultaneous operation of clock and gravimetry in a Wannier-Stark optical lattice clock, APS Global Physics Summit 2026, session ``Quantum Sensors and Tests of Fundamental Physics II'' (2026).
\bibitem{Zych2011} M.~Zych, F.~Costa, I.~Pikovski, and \v{C}.~Brukner, Quantum interferometric visibility as a witness of general relativistic proper time, Nat. Commun. \textbf{2}, 505 (2011).
\bibitem{ZychBrukner} M.~Zych and \v{C}.~Brukner, Quantum formulation of the Einstein equivalence principle, Nat. Phys. \textbf{14}, 1027 (2018).
\bibitem{SchwartzGiulini} P.~K.~Schwartz and D.~Giulini, Post-Newtonian Hamiltonian description of an atom in a weak gravitational field, Phys. Rev. A \textbf{100}, 052116 (2019).
\bibitem{Xu} V.~Xu, M.~Jaffe, C.~D.~Panda, S.~L.~Kristensen, L.~W.~Clark, and H.~M\"uller, Probing gravity by holding atoms for 20 seconds, Science \textbf{366}, 745 (2019).
\bibitem{PandaNP} C.~D.~Panda, M.~Tao, J.~Egelhoff, M.~Ceja, V.~Xu, and H.~M\"uller, Coherence limits in lattice atom interferometry at the one-minute scale, Nat. Phys. \textbf{20}, 1234 (2024).
\bibitem{Panda} C.~D.~Panda, M.~J.~Tao, M.~Ceja, J.~Khoury, G.~M.~Tino, and H.~M\"uller, Measuring gravitational attraction with a lattice atom interferometer, Nature (London) \textbf{631}, 515 (2024).
\bibitem{Roura2020} A.~Roura, Gravitational Redshift in Quantum-Clock Interferometry, Phys. Rev. X \textbf{10}, 021014 (2020).
\bibitem{Tobar} G.~Tobar, S.~Haine, F.~Costa, and M.~Zych, Mass-energy equivalence in gravitationally bound quantum states of the neutron, Phys. Rev. A \textbf{106}, 052801 (2022).
\bibitem{LemondeWolf} P.~Lemonde and P.~Wolf, Optical lattice clock with atoms confined in a shallow trap, Phys. Rev. A \textbf{72}, 033409 (2005).
\bibitem{Zheng2023} X.~Zheng, J.~Dolde, M.~C.~Cambria, H.~M.~Lim, and S.~Kolkowitz, A lab-based test of the gravitational redshift with a miniature clock network, Nat. Commun. \textbf{14}, 4886 (2023).
\bibitem{Delva} P.~Delva, N.~Puchades, E.~Sch\"onemann, F.~Dilssner, C.~Courde, S.~Bertone, F.~Gonzalez, A.~Hees, Ch.~Le~Poncin-Lafitte, F.~Meynadier \emph{et al.}, Gravitational Redshift Test Using Eccentric Galileo Satellites, Phys. Rev. Lett. \textbf{121}, 231101 (2018).
\bibitem{Takamoto} M.~Takamoto, I.~Ushijima, N.~Ohmae, T.~Yahagi, K.~Kokado, H.~Shinkai, and H.~Katori, Test of general relativity by a pair of transportable optical lattice clocks, Nat. Photonics \textbf{14}, 411 (2020).
\bibitem{SM} See the Supplemental Material following the references for the derivation in a static field, the finite-packet corrections, the uncertainty budget, and the numerical checks, which includes Refs.~\cite{Code,Pikovski,HoggHuberman}.
\bibitem{Code} G.~B.~Bagci, A.~Patel, and T.~Oikonomou, Jupyter notebook for ``Weighing an Atom's Rest Energy with Its Own Clock'', \href{https://github.com/thomasoikonomou1/Weighing-an-Atom-s-Rest-Energy-with-Its-Own-Clock}{https://github.com/thomasoikonomou1/Weighing-an-Atom-s-Rest-Energy-with-Its-Own-Clock} (2026).
\bibitem{Pikovski} I.~Pikovski, M.~Zych, F.~Costa, and \v{C}.~Brukner, Universal decoherence due to gravitational time dilation, Nat. Phys. \textbf{11}, 668 (2015).
\bibitem{HoggHuberman} T.~Hogg and B.~A.~Huberman, Recurrence Phenomena in Quantum Dynamics, Phys. Rev. Lett. \textbf{48}, 711 (1982).
\bibitem{Ufrecht} C.~Ufrecht, F.~Di~Pumpo, A.~Friedrich, A.~Roura, C.~Schubert, D.~Schlippert, E.~M.~Rasel, W.~P.~Schleich, and E.~Giese, Atom-interferometric test of the universality of gravitational redshift and free fall, Phys. Rev. Res. \textbf{2}, 043240 (2020).
\bibitem{DiPumpo} F.~Di~Pumpo, C.~Ufrecht, A.~Friedrich, E.~Giese, W.~P.~Schleich, and W.~G.~Unruh, Gravitational Redshift Tests with Atomic Clocks and Atom Interferometers, PRX Quantum \textbf{2}, 040333 (2021).
\bibitem{Paczos} J.~Paczos, J.~Foo, and M.~Zych, Witnessing mass-energy equivalence with trapped atom interferometers, Quantum \textbf{9}, 1827 (2025).
\bibitem{Hu2017} L.~Hu, N.~Poli, L.~Salvi, and G.~M.~Tino, Atom Interferometry with the Sr Optical Clock Transition, Phys. Rev. Lett. \textbf{119}, 263601 (2017).
\bibitem{Tolman} R.~C.~Tolman, On the weight of heat and thermal equilibrium in general relativity, Phys. Rev. \textbf{35}, 904 (1930).
\bibitem{Will} C.~M.~Will, The Confrontation between General Relativity and Experiment, Living Rev. Relativ. \textbf{17}, 4 (2014).
\bibitem{Nordtvedt} K.~Nordtvedt, Quantitative relationship between clock gravitational ``red-shift'' violations and nonuniversality of free-fall rates in nonmetric theories of gravity, Phys. Rev. D \textbf{11}, 245 (1975).
\bibitem{Li2026} J.~Li, S.~Das, X.~Ma, T.~Zanon-Willette, S.-Y.~Lan, C.~C.~Kwong, and D.~Wilkowski, Magic-wavelength matter-wave interferometry with optical clock states, arXiv:2608.17576.
\bibitem{Aeppli2022} A.~Aeppli, A.~Chu, T.~Bothwell, C.~J.~Kennedy, D.~Kedar, P.~He, A.~M.~Rey, and J.~Ye, Hamiltonian engineering of spin-orbit--coupled fermions in a Wannier-Stark optical lattice clock, Sci. Adv. \textbf{8}, eadc9242 (2022).
\bibitem{Kim2025} K.~Kim, A.~Aeppli, W.~Warfield, A.~Chu, A.~M.~Rey, and J.~Ye, Atomic Coherence of 2 Minutes and Instability of $1.5\times10^{-18}$ at 1 s in a Wannier-Stark Lattice Clock, Phys. Rev. Lett. \textbf{135}, 103601 (2025).
\bibitem{Zheng2022} X.~Zheng, J.~Dolde, V.~Lochab, B.~N.~Merriman, H.~Li, and S.~Kolkowitz, Differential clock comparisons with a multiplexed optical lattice clock, Nature (London) \textbf{602}, 425 (2022).
\bibitem{Tarallo} M.~G.~Tarallo, T.~Mazzoni, N.~Poli, D.~V.~Sutyrin, X.~Zhang, and G.~M.~Tino, Test of Einstein Equivalence Principle for 0-Spin and Half-Integer-Spin Atoms: Search for Spin-Gravity Coupling Effects, Phys. Rev. Lett. \textbf{113}, 023005 (2014).
\bibitem{Ushijima} I.~Ushijima, M.~Takamoto, M.~Das, T.~Ohkubo, and H.~Katori, Cryogenic optical lattice clocks, Nat. Photonics \textbf{9}, 185 (2015).
\bibitem{Aeppli2024} A.~Aeppli, K.~Kim, W.~Warfield, M.~S.~Safronova, and J.~Ye, Clock with $8\times10^{-19}$ Systematic Uncertainty, Phys. Rev. Lett. \textbf{133}, 023401 (2024).
\end{thebibliography}
\end{document}